\documentclass[10pt,conference]{IEEEtran}

\usepackage{xcolor}
\usepackage{listings}
\usepackage{float}
\usepackage{booktabs}
\usepackage{url}
\usepackage{tikz}
\usepackage{hyperref}
\usetikzlibrary{shapes.geometric, arrows.meta, positioning, fit, backgrounds, calc}

\title{AIRun: A Production Framework for Failure-Driven MCP Tool Evolution}

\author{
\IEEEauthorblockN{Abhijeet Apsunde}
\IEEEauthorblockA{eBay Inc., USA\\ORCID: 0009-0004-6618-7450}
\and
\IEEEauthorblockN{Sai Charan Malipeddy}
\IEEEauthorblockA{eBay Inc., USA\\ORCID: 0009-0008-3570-3642}
\and
\IEEEauthorblockN{Paul Son}
\IEEEauthorblockA{eBay Inc., USA\\ORCID: 0009-0008-3263-4223}
\and
\IEEEauthorblockN{Prasad Wali}
\IEEEauthorblockA{eBay Inc., USA\\ORCID: 0009-0006-9538-5522}
}

\begin{document}
\maketitle

\begin{abstract}
AIRun is a production data-access server that exposes observability
capabilities for eBay's messaging infrastructure through the Model
Context Protocol (MCP), used by an existing LLM-based incident
investigation agent operated by on-call engineers. We report six months
of production experience building and operating AIRun. Production
deployment exposed recurring agent-specific failure modes that are less
visible in conventional human-facing API workflows: agents omitted
critical query constraints, misinterpreted ambiguous schema
descriptions, and failed silently on timeout. In response, we evolved
AIRun through a reusable engineering loop--instrument, observe,
diagnose, remediate, verify, repeated as new failures surface. We
document how this loop was applied at AIRun as five deployment
milestones: instrument tool use for agent visibility, catalog recurring
failures by root cause, evolve tool descriptions with anti-pattern
examples, introduce asynchronous execution for long-running queries, and
reduce token overhead as the tool suite grows. The later milestones
reflect remedies selected for constraints specific to our deployment,
not steps every adopting team will need.

Across 1,200+ production agent queries and 89 documented failures,
execution success increased from 60\% in the initial deployment to
85\% at the end of a structured Jan--Mar 2026 measurement period, while
partition-filter omission decreased from 75\% to 5\%. A separate
December 2026 gateway-log snapshot recorded 93.6\% call success across
1,446 calls from 21 engineer accounts, indicating continued production
use beyond the original measurement period; it is a different log
pipeline over a later window, reported separately rather than as a
continuation of the same series. We also describe a concurrent
development workflow in which production session logs feed an
AI-assisted implementation loop under human code review, delivering
15 pull requests in four weeks at approximately 32 human hours. Through
five production case studies, we report the engineering practices that
proved useful, their limitations--including that execution success does
not capture semantic correctness and that per-phase causal attribution is
not established--and lessons for practitioners building AI-consumable
tools.
\end{abstract}


% --------------------------------------------------
\section{Introduction}

Organizations rapidly adopting AI-assisted workflows face a practical
software-engineering problem: production AI tools must evolve as agents
expose failure modes that are difficult to anticipate during initial
design. Building tooling from requirements upfront is expensive and
speculative, yet a minimal tool deployed too quickly produces poor agent
outcomes that undermine adoption. Practical teams need a process that
starts with minimal investment, earns continued investment from visible
early results, and evolves the tool through actual usage rather than
anticipated usage.

The emergence of Model Context Protocol (MCP) servers and LLM
function-calling APIs has created a new class of software artifact: tools
designed to be consumed by AI agents rather than human developers. This
inversion introduces failure modes that are less visible in conventional
human-facing API engineering workflows.

When a human developer misuses an API, the failure is visible and
interpretable--a 400 error, a stack trace, a wrong result that the
developer notices. When an AI agent misuses a tool, the failure is often
silent or misattributed: the agent generates a syntactically correct SQL
query that omits a critical partition filter, causing a full table scan
that times out. The agent cannot distinguish between ``my query was
wrong'' and ``the infrastructure is slow.'' The tool developer sees a
timeout metric but cannot tell whether the AI constructed a bad query or
the cluster was overloaded.

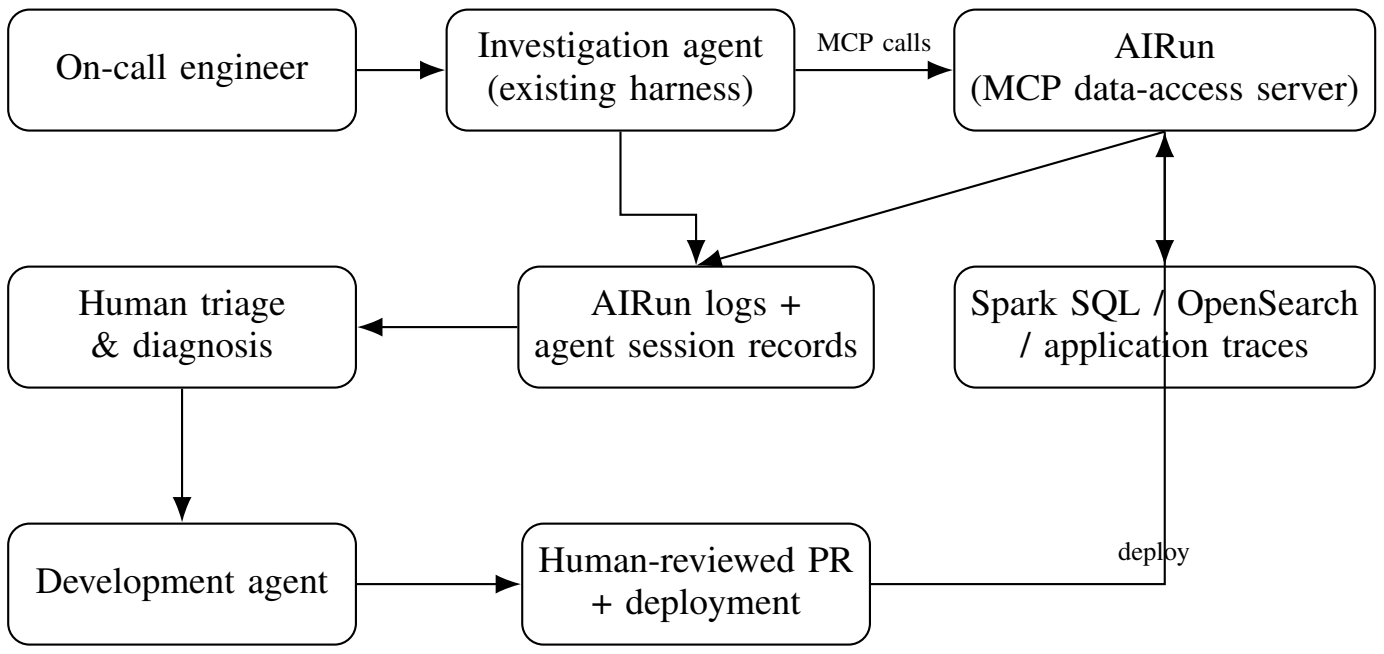
\begin{figure}[t]
\centering
\begin{tikzpicture}[
  box/.style={draw, rounded corners, align=center, minimum height=0.8cm, minimum width=2.3cm, font=\scriptsize, inner sep=3pt},
  arr/.style={-Latex}
]
  \node[box] (eng)      at (0, 2.6)   {On-call engineer};
  \node[box] (agent)    at (2.9, 2.6) {Investigation agent\\(existing harness)};
  \node[box] (airun)    at (6.5, 2.6) {AIRun\\(MCP data-access server)};
  \node[box] (backends) at (6.5, 0.9) {Spark SQL / OpenSearch\\/ application traces};
  \node[box] (logs)     at (3.4, 0.9) {AIRun logs +\\agent session records};
  \node[box] (triage)   at (0, 0.9)   {Human triage\\\& diagnosis};
  \node[box] (devagent) at (0, -0.8)  {Development agent};
  \node[box] (pr)       at (3.4, -0.8) {Human-reviewed PR\\+ deployment};

  \draw[arr] (eng) -- (agent);
  \draw[arr] (agent) -- node[above, font=\tiny]{MCP calls} (airun);
  \draw[arr] (airun) -- (backends);
  \draw[arr] (airun.south) -- (logs.north);
  \draw[arr] (agent.south) -- ++(0,-0.55) -| (logs.north);
  \draw[arr] (logs) -- (triage);
  \draw[arr] (triage) -- (devagent);
  \draw[arr] (devagent) -- (pr);
  \draw[arr] (pr.east) -| node[above, xshift=-2pt, font=\tiny, pos=0.5]{deploy} (airun.south);
\end{tikzpicture}
\caption{System context: an existing investigation agent calls AIRun's
MCP tools against production backends; AIRun's own invocation logs and
the agent's session records feed a separate, human-reviewed development
loop that changes AIRun (Section~\ref{sec:loop}).}
\label{fig:system-context}
\end{figure}

\textbf{What AIRun is.} AIRun is a production data-access server that
exposes observability capabilities for eBay's messaging infrastructure
(a distributed Spark SQL event store, an OpenSearch index, and
application traces) through MCP tool calls. A pre-existing LLM-based
investigation agent, operated by an on-call engineer, invokes AIRun's
tools during live incident response; AIRun instruments its own tool
invocations for this purpose. AIRun is not a general monitoring service
for arbitrary MCP servers, and it is not itself the investigation agent.
A separate, AI-assisted development workflow (Section~\ref{sec:loop})
consumes selected production session records to propose changes to
AIRun's tools under human review. Figure~\ref{fig:system-context} shows
these roles and their relationship.

In our production deployment of AIRun, we found existing agent-side
approaches insufficient for a recurring engineering problem: using
observed agent failures to systematically evolve the tool interface
itself. Existing work addresses agent
self-correction~\cite{shinn2023reflexion}--teaching the agent to recover
from its own mistakes--but does not address the complementary
tool-developer-side problem: how to build tools that agents are less
likely to misuse in the first place.

This paper reports six months of production experience with AIRun, an
MCP observability server at eBay. Our contributions are organized into
three areas:

\textbf{(A) A failure-driven engineering \textit{process}}: how to get
from an observed agent failure to a verified tool change. A
developer-actionable root-cause taxonomy, runtime \texttt{failureStage}
instrumentation to classify failures as they occur, and a bootstrap
sequence from minimal viable tool to production-ready that we document
as deployment milestones (Section~\ref{sec:methodology-generic-vs-conditional}),
not a fixed universal recipe.

\textbf{(B) Specific tool-interface \textit{remedies}} that came out of
applying (A) in our deployment: a tool description anti-pattern format
with explicit correct/incorrect examples; a developer-facing
correlation ID and \texttt{failureStage} logging schema that lets a
tool developer reconstruct what an agent did from a single log lookup;
and a three-stage async architecture for calls that exceed our
harness's synchronous timeout. These are worked examples of the
process in (A) applied to constraints specific to our deployment, not
additional generic steps.

\textbf{(C) A human-reviewed workflow connecting the two}: production
session logs from (A)'s failure catalog feed a separate AI-assisted
development loop, under human code review, that implements the remedies
in (B). Five production case studies (Section~\ref{sec:results})
illustrate this workflow end to end, from an observed failure through a
verified fix.

We describe their application in AIRun and report quantitative and
qualitative observations from six months of production operation.

% --------------------------------------------------
\section{Background and Motivation}

\subsection{Model Context Protocol and LLM Tool Calling}

The Model Context Protocol~\cite{mcp-spec} defines a
standard interface for exposing tools to LLM agents. An MCP server
exposes named tools with descriptions, input schemas, and synchronous
call semantics. The agent reads tool descriptions, selects tools,
constructs arguments, and interprets responses--all through natural
language understanding applied to structured schemas.

The synchronous call constraint is significant for analytical workloads.
In our production agent environment, synchronous MCP tool calls were
subject to a 120-second timeout. For queries executed over distributed
engines such as Apache Spark, this constraint is frequently violated by
legitimate queries.

\subsection{The Tool-Developer Problem}

Consider a concrete example from our deployment. AIRun exposes
an \texttt{executeSparkSQL} tool that executes SQL
against a distributed event store containing 174 million daily events
partitioned by \texttt{dateAndHour}. The tool description initially read:
\textit{``Execute Spark SQL against the messaging event store.''}

In production, 75\% of AI-generated queries omitted the
\texttt{dateAndHour} partition filter. Each such query triggered a full
table scan, consuming cluster resources and timing out. The agent
received a timeout error but could not determine whether the query was
wrong or the cluster was slow. From the tool developer's perspective, the
timeout metric gave no signal about query quality.

This failure mode--systematic, invisible to standard observability,
rooted in ambiguous tool description--is representative of a class of
problems that traditional API engineering workflows do not naturally
surface.

\subsection{Why Existing Approaches Were Insufficient}

Agent self-correction approaches such as Reflexion~\cite{shinn2023reflexion}
and AgentDebug~\cite{agentdebug2025} address agent-side
recovery: the agent detects its failure and retries with a corrected
approach. These do not prevent systematic mistakes from occurring in the
first place and do not provide tool developers with actionable signals.

Standard API observability (latency histograms, error rate dashboards,
distributed tracing~\cite{sigelman2010dapper}) provides no signal about
whether an AI agent constructed a semantically correct request. A query
that times out due to a missing partition filter is indistinguishable
from a timeout due to cluster overload.

% --------------------------------------------------
\section{Methodology}

\textbf{Investigation approach.} This work is a longitudinal production
investigation rather than a controlled experiment. Over six months, we
collected agent tool invocations, structured session logs, production
failures, and incident investigations as AIRun evolved. We used recurring
failures as the unit of engineering feedback: failures were categorized by
root cause, corresponding tool changes were deployed, and subsequent
production observations were used to determine whether the targeted failure
recurred.

\label{sec:methodology-generic-vs-conditional}
The reusable engineering loop consists of instrumentation, observation,
diagnosis, remediation, and verification, repeated as new failures
surface: instrument a capability-narrow service; observe real usage;
diagnose selected failures; choose a remedy based on the diagnosis;
verify the fix and monitor for recurrence. This loop is independent of
backend, domain, or remedy--any team instrumenting an MCP tool for
agent visibility and feeding observed failures back into the tool can
apply it.

The following five phases describe how this loop was applied at
AIRun over six months, as deployment milestones rather than required
stages for every adopter. Phases~1--3 (instrumentation, failure
cataloging, description evolution) address constraints common to most
MCP tool deployments--an uninstrumented tool, unclassified failures,
and ambiguous tool descriptions, respectively--and are likely to recur
across backends. Phases~4 and~5 (asynchronous execution, the
handshake tool) address constraints specific to our deployment: a
synchronous call-timeout ceiling and token overhead from a growing
tool suite. A team whose tool calls complete well under its harness's
timeout, or whose tool suite stays small, may never need Phase~4
or~5; we document them as worked examples of the loop applied to a
concrete constraint, not as mandatory steps.

\subsection{Phase 1: Bootstrap with Instrumented Minimal Viable Tool}

Deploy a tool with a narrow set of agent-facing capabilities--not a
narrow set of production safeguards--and prioritize failure
instrumentation early, so the loop in Phase~2 has something to observe
as soon as agents start using the tool.

\textbf{Bootstrap rationale.} Building AI tooling from requirements is
speculative: the failure modes that matter most in production are
difficult to anticipate before agents actually use the tool, because
many of them only manifest under sustained, repeated, long-running
agent interaction rather than in a single authenticated connect-query-
return cycle. Our approach inverts the typical specification-first
process for \textit{agent-facing capability}, while holding foundational
production engineering (authentication, connectivity, access control)
to the same bar any production service requires from day one. A small
team implements a production-ready but capability-narrow MVP in
approximately one week--fully authenticated and functional end to end,
but exposing only the minimum agent-facing surface needed to serve the
target data source--and operates it under real production usage
immediately. All subsequent capability additions and bug fixes are
motivated by observed usage rather than anticipated usage; so are the
operational-lifecycle requirements (Section~\ref{sec:mvp-auth-lifecycle})
that conventional pre-deployment testing does not naturally exercise.
This limits upfront engineering investment in agent-facing capability,
while tying subsequent investment to documented production failures or
inefficiencies. AI-assisted implementation (the development
agent described in Section~\ref{sec:loop}) further reduces the person-hours
required per iteration, which helps sustain iterative development as the tool matures.

\textbf{MVP scope.} In our deployment, a small engineering team
implemented the initial AIRun in one week. The MVP exposes: natural language query
acceptance, table schema and metadata, SQL execution, result return.
Minimal viability here refers to the scope of agent-facing capabilities,
not the omission of foundational production requirements: the initial
implementation included functional authentication and connectivity to
the underlying data sources from day one, and a connection that
established, queried, and returned a result worked correctly in initial
testing. What the MVP did not anticipate was a credential lifecycle
requirement that only manifests under sustained usage--see
Section~\ref{sec:mvp-auth-lifecycle}.

\textbf{Instrumentation.} In AIRun, every tool invocation--success
or failure, across every tool and data source--writes an entry through
the same internal, developer-facing ops-log call site; these fields are
a logging schema, not the object returned to the calling agent (described
below). What differs by tool is the field content, not whether an entry
is written: \texttt{correlationId} and \texttt{status} are populated
uniformly, but \texttt{failureStage} (Listing~\ref{lst:schema}) is a
free-text convention embedded in the log detail by the SQL/Kyuubi tool
code specifically; other tools (e.g., OpenSearch) write a full ops-log
entry on every call but do not embed a \texttt{failureStage} token in it.
This structured correlation-ID/failureStage convention was introduced
partway through our measurement period, not from initial deployment: it
dates to a 2026-02-17 change that added correlation-ID tracking and this
logging convention to the MCP tool layer, which previously had none. A
dedicated, Sherlock-queryable ops-log file consolidating this logging
(distinct from the plain CAL events used before it) was added still
later, after the Jan--Mar 2026 measurement window closed--see
Section~\ref{sec:current-snapshot}.

\begin{lstlisting}[caption={Correlation ID ops-log schema (developer-facing)},
                   label={lst:schema}]
{
  "correlationId": "a7f3c9d1-...",
  "traceId":        "x7d2f9ab1c...",
  "status":        "ERROR",
  "failureStage":  "KYUUBI_TIMEOUT",
  "errorMessage":  "Query exceeded 120s timeout",
  "sql":           "SELECT COUNT(*) FROM ..."
}
\end{lstlisting}

\textbf{Runtime failure stages.} \texttt{failureStage} takes one of six
values: \texttt{VALIDATION} (the request carries no SQL text),
\texttt{SQL\_VALIDATION} (the SQL text fails schema or syntax
validation), \texttt{CONNECTION\_POOL}, \texttt{KYUUBI\_TIMEOUT},
\texttt{KYUUBI\_EXECUTION}, and \texttt{UNKNOWN} as a fallback for
exceptions that do not match the other categories.
The \texttt{KYUUBI\_TIMEOUT} prefix distinguishes query-level timeouts
from environment-level timeout events. These runtime stages are distinct
from the root-cause categories described in Phase~2; together they form
the two layers of failure visibility the methodology requires.
\texttt{failureStage} is specific to the SQL/Kyuubi execution path; other
tools (e.g., OpenSearch) write the same ops-log entry on every call but
never embed a \texttt{failureStage} token in it.

This schema serves one consumer directly: the tool developer, who
searches logs by \texttt{correlationId} to reconstruct what the agent
did. The AI agent itself does not receive \texttt{failureStage} or a
structured recommendations list in its response; on error, the agent
sees only a \texttt{status} field and a plain-text \texttt{message}
(e.g., ``Query execution failed: ...''), the same field a human caller
of the underlying REST path would see. Where a response message happens
to be actionable (for example, naming the timeout that occurred), that
actionability comes from the message text itself, not from a separate,
structured field the agent parses. Tool descriptions, not per-error
response fields, are what carry explicit remediation guidance (e.g.,
``use executeQueryAsync for queries $>$60s'') to the agent, delivered at
session start via the handshake tool (Phase~5) rather than computed per
failure.

\subsection{MVP Scope vs. Operational Discovery: the Credential Lifecycle Example}
\label{sec:mvp-auth-lifecycle}

The MVP's minimal scope applied to agent-facing capability, not to
foundational production engineering, and the credential-lifecycle
failure described below illustrates the distinction concretely.

The initial AIRun implementation included functional authentication and
connectivity to the underlying data sources; a connection that
authenticated, queried, and returned a result worked correctly from the
first week of deployment and in the functional testing that preceded
it. What the MVP did not anticipate was a credential lifecycle
requirement: authentication tokens expired after 30 minutes, and
investigations that ran longer than that--an agent executing a long
multi-query session, not a single short-lived connection--began failing
mid-session with no renewal path. The functional testing performed
before deployment established a connection, executed a query, and
confirmed a result within seconds; it did not include a dedicated test
for behavior beyond the 30-minute credential boundary, and no such test
existed at the time. This was a problem that sustained, agent-driven
usage exposed; the point of Phase~1 is that production usage surfaces
this class of requirement without requiring the engineering team to
have anticipated every such scenario up front.

Table~\ref{tab:requirement-classes} distinguishes three classes of
requirement that the failure-driven loop surfaced over six months, and
how each was treated.

\begin{table}[t]
  \caption{Requirement classes surfaced over six months of operation.}
  \label{tab:requirement-classes}
  \centering
  \begin{tabular}{p{1.7cm}p{2.5cm}p{1.9cm}}
    \toprule
    Class & Examples & Treatment \\
    \midrule
    Foundational functionality &
      Authentication, connectivity, query execution &
      Implemented in MVP \\
    \addlinespace
    Operational lifecycle requirements &
      Credential renewal, connection pooling, cross-pod result retrieval &
      Refined through sustained production usage \\
    \addlinespace
    Agent-specific interaction requirements &
      Anti-pattern annotations, schema disambiguation, stale capability context &
      Discovered through observed agent behavior \\
    \bottomrule
  \end{tabular}
\end{table}

Failure-driven bootstrapping, applied to this example, surfaced how
sustained, real agent usage changes the operational requirements of
software that was already functionally correct at deployment.

\subsection{Phase 2: Production Failure Cataloging}

Use an AI agent for real production tasks against the instrumented tool.
Every tool call and response is recorded in raw session logs; when an
operator identifies a failure worth addressing, they direct the agent to
extract it into a structured record (Listing~\ref{lst:log}), the same
operator-driven selection process described in
Section~\ref{sec:loop}. In our deployment, over Jan--Mar 2026 the corpus
comprised: 47 production incident investigations, 1,200+ AI agent queries
across Spark SQL, OpenSearch, and application traces, 89 operator-selected
query failures documented with root cause analysis, and 12 major RCA
documents produced by AI agents. The 89 is a selected, triaged subset of
observed failures, not a complete census of every execution failure in
the 1,200+ query corpus; we did not retain a complete mapping between
these structured records and the full set of logged execution failures.

\begin{lstlisting}[caption={Extracted feature/bug request format},
                   label={lst:log}]
## Session: 2026-01-15
### Observation
AI takes 5-6 exploratory queries per session to understand
schema and data distribution before writing target query.

### Root Cause
Tool exposes raw table schema with no context on data
patterns, cardinality, or access patterns.

### Root-Cause Category
SEMANTIC -- schema misinterpretation

### Proposed Tool Change
Add source-code-derived annotations to tool descriptions
describing data patterns and typical query shapes.
\end{lstlisting}

\textbf{Root-cause categories} (distinct from runtime failure stages):
\begin{itemize}
  \item \textbf{Ambiguous description} -- tool description does not
        convey the constraint
  \item \textbf{Missing example} -- agent cannot infer correct usage
        without examples
  \item \textbf{Infrastructure} -- auth expiry, connection exhaustion,
        timeout
  \item \textbf{Stale context} -- agent's accumulated session memory
        contains a negative capability claim that has since become
        false; agent accepts it without re-verification
\end{itemize}
Listing~\ref{lst:log} is a verbatim historical record from Jan 2026 and
uses the label \texttt{SEMANTIC}, an earlier working name for what this
specific failure--the agent inferring incorrect query shape from an
unannotated schema--was later consolidated into \textbf{Missing example}
above; we retain the listing's original wording rather than rewrite
historical records, and note the mapping here explicitly.

Table~\ref{tab:taxonomy} maps each root-cause category to its primary
mechanism in our deployment and the phase that addresses it.

\begin{table}[t]
  \caption{Root-cause category taxonomy with detection and remediation
           mechanisms from our deployment.}
  \label{tab:taxonomy}
  \centering
  \begin{tabular}{p{1.6cm}p{1.8cm}p{1.7cm}p{1.5cm}}
    \toprule
    Category & Example & Mechanism & Phase \\
    \midrule
    Ambiguous description &
      Partition filter omitted (75\%) &
      Anti-pattern annotations &
      3 \\
    \addlinespace
    Missing example &
      5--6 exploratory queries/session &
      Schema annotations + cardinality notes &
      3 \\
    \addlinespace
    Infrastructure &
      JWT 401 at 30\,min; pool latency &
      Per-conn refresh; HikariCP &
      1, 4 \\
    \addlinespace
    Stale context &
      Negative capability claim (``OpenSearch is MCP-only'') accepted without re-verification &
      Session-log review + capability probing &
      2, 3 \\
    \bottomrule
  \end{tabular}
\end{table}

\subsection{Phase 3: Tool Description and Schema Evolution}

For failures whose root cause is an ambiguous or incomplete tool
description, update tool metadata with anti-pattern examples embedded
directly in the description (Listing~\ref{lst:antip}); infrastructure or
stale-context failures (Table~\ref{tab:taxonomy}) are instead addressed by
the code- or process-level remedies described in Phases~4 and~5 and
Table~\ref{tab:lineage}. We term the description-level examples
\textit{error prevention
annotations}.

\begin{lstlisting}[float=t, caption={Anti-pattern format in tool description},
                   label={lst:antip}]
CRITICAL: Every query MUST include dateAndHour partition
filter. Without it = full table scan on 174M+ daily
events = catastrophic timeout.

CORRECT:
  WHERE dateAndHour = '2026-02-13--14'
  WHERE dateAndHour >= '2026-02-13--08'
    AND dateAndHour < '2026-02-13--11'

WRONG:
  WHERE service = 'ORCH_SVC'
  -- missing partition filter -- will timeout!
\end{lstlisting}

When schema ambiguity is the root cause, add disambiguation tools (e.g.,
a \texttt{describeIndices} tool that returns structured metadata about
available data sources). Measure improvement rate per failure pattern
before and after each update cycle.

\subsection{Phase 4: Async Architecture for Timeout Avoidance}
\label{sec:async}

The 120-second synchronous timeout in our production agent environment
is a hard constraint for analytical workloads. We implemented a
three-stage async architecture:

\textbf{Stage 1--Synchronous with error messaging.} On timeout, return
an error whose message text names the async path as the recommended
next step, rather than a bare timeout with no guidance.

\textbf{Stage 2--In-memory async submit/poll.} Client submits query and
receives \texttt{queryId}. Client polls for status and retrieves result
when complete. State held in server memory.

\textbf{Stage 3--Distributed async.} \texttt{queryId} tracked in
external key-value store, enabling any pod to serve poll and result
requests. Large results ($>$1\,MB) stored in object storage. Handles
pod restarts and load-balanced deployments transparently.

The three-stage progression was itself a product of the bootstrap loop:
Stage~1 was deployed first; Stage~2 implemented after cataloging timeout
failures; Stage~3 after cataloging cross-pod result loss.

\subsection{Phase 5: Token Economy Optimization via Handshake Tool}
\label{sec:phase5}
\label{sec:handshake}

As tool descriptions grew through Phases~3 and~4, token overhead increased substantially. The \texttt{QueryTool} description reached $\sim$3,000--4,000 characters, an estimated $\sim$1,200 tokens per call based on description length; we did not independently verify this against billed or cached input-token counts from the harness. \textbf{SessionInitializeTool (handshake)} delivers all operational knowledge once at session start; all other tools are reduced to $\sim$75-character stubs.

A complementary technique is instructing the agent (via the handshake) to prefer summary SQL over row-level retrieval, and to use REST-calling helper scripts for mechanical multi-step extractions. A 322-template production attribution pipeline (the same session described in Case Study~5, Section~\ref{sec:case-study-5}) used 32,100 tokens via REST vs.\ an estimated 616,500 for an equivalent MCP approach -- an estimated 95\% reduction relative to the calculated MCP comparator; the MCP figure is a calculated comparator for the same workload, not a measured run. The practical rule in our deployment: \textit{mechanical extraction} (script) vs.\ \textit{contextual reasoning} (MCP).

% --------------------------------------------------
\section{The Closed-Loop Concurrent Agent Development Cycle}
\label{sec:loop}

\begin{figure}[t]
\centering
\begin{tikzpicture}[
  node distance=0.5cm and 0.8cm,
  box/.style={rectangle, draw, rounded corners=3pt, minimum width=1.45cm,
              minimum height=0.55cm, align=center, font=\scriptsize},
  artifact/.style={rectangle, draw, dashed, rounded corners=2pt,
                   minimum width=1.45cm, minimum height=0.55cm,
                   align=center, font=\scriptsize, fill=yellow!15},
  arrow/.style={-{Stealth[length=2mm]}, thick},
  lbl/.style={font=\scriptsize, align=center}
]

%% -- TOP ROW: Engineer -> Agent 1 -> AIRun -> Failure --
\node[box, fill=blue!15]  (engineer) {On-Call\\Engineer};
\node[box, fill=purple!15, right=of engineer] (agent1) {Agent 1\\(Usage)};
\node[box, fill=orange!15, right=of agent1]   (mcpserver) {AIRun\\(Prod)};
\node[artifact,            right=of mcpserver] (failure) {Failure};

%% -- MIDDLE: Session Log --
\node[artifact, fill=green!15, below=0.9cm of agent1, xshift=1.5cm]
  (sessionlog) {Session Log\\+ Bug File};

%% -- BOTTOM ROW: Agent 2 -> PR -> Deploy --
\node[box, fill=purple!15, below=2.0cm of agent1] (agent2) {Agent 2\\(Dev)};
\node[box, fill=gray!15,   right=of agent2]        (pr)     {PR +\\Review};
\node[box, fill=blue!15,   right=of pr]             (deploy) {Deploy};

%% -- TOP ROW ARROWS --
\draw[arrow] (engineer)   -- node[above, lbl]{Task}     (agent1);
\draw[arrow] (agent1)     -- node[above, lbl]{Call}     (mcpserver);
\draw[arrow] (mcpserver)  -- node[above, lbl]{Failure}  (failure);

%% -- Failure -> Session Log --
\draw[arrow] (failure.south) -- ++(0,-0.4) -| (sessionlog.north);
\node[lbl, anchor=west, xshift=0.15cm] at ($(failure.south)+(0,-0.4)$) {Extract};

%% -- Session Log -> Agent 2 --
\draw[arrow] (sessionlog.west) -- ++(-0.5,0) |-
  node[above, lbl, pos=0.25]{Bug file} (agent2.north);

%% -- BOTTOM ROW ARROWS --
\draw[arrow] (agent2) -- node[above, lbl]{Impl.}  (pr);
\draw[arrow] (pr)     -- node[above, lbl]{Merged} (deploy);

%% -- Deploy -> AIRun (Updated) --
\draw[arrow] (deploy.north) -- ++(0,0.75)
  node[right, lbl, xshift=0.08cm]{Updated} -| (mcpserver.south);

%% -- Smoke tests loop --
\draw[arrow, dashed] (deploy.south) -- ++(0,-0.38) -|
  node[below, lbl]{Smoke tests} (agent2.south);

\end{tikzpicture}
\caption{Closed-Loop Concurrent Agent Development Cycle. Agent~1
performs production tasks via AIRun; failures are extracted as structured
bug files. Agent~2 implements changes as pull requests reviewed by a
human. Smoke tests confirm each fix.}
\label{fig:loop}
\end{figure}
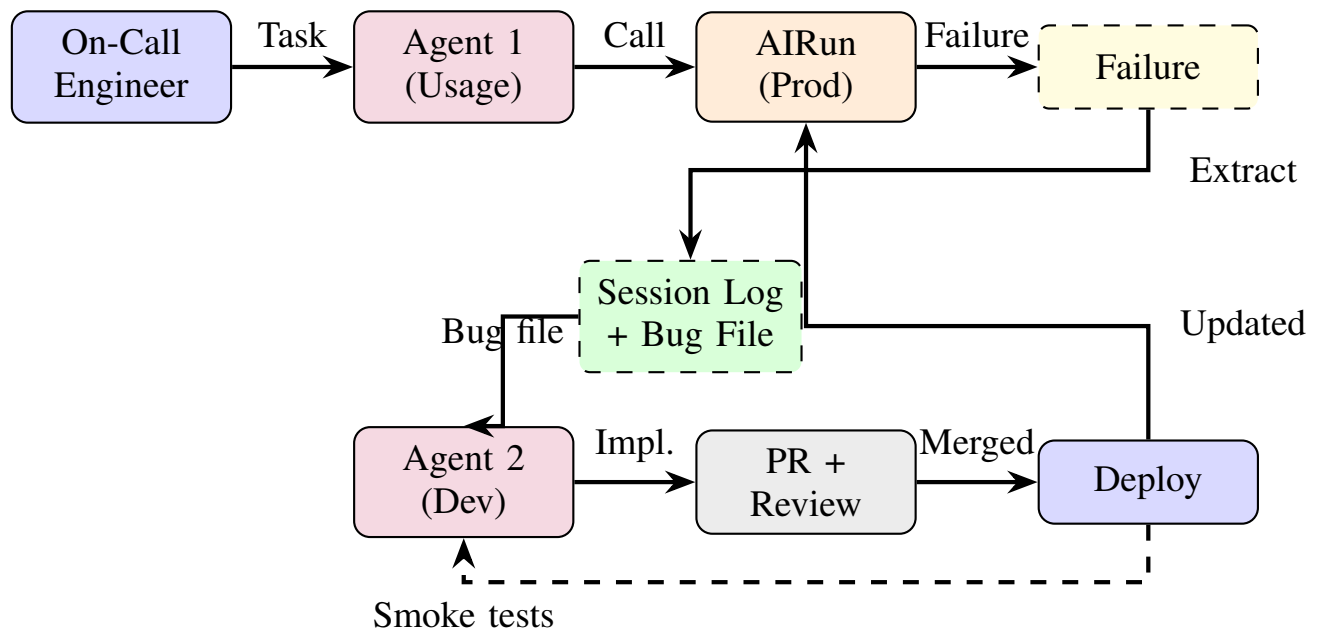

A significant acceleration of the methodology came from connecting the
two agent sessions--production usage and tool development--via
structured session logs (Figure~\ref{fig:loop}).

\textbf{Agent~1 (Usage agent).} An engineer uses an AI agent to perform
production tasks against AIRun. All tool calls and responses are
recorded as raw session logs. When the operator identifies an issue worth
addressing, they instruct Agent~1 to extract it: the agent reads the
relevant portion of the session log and produces a dedicated, structured
feature or bug request as a separate \texttt{.md} file committed to
the repository.

\textbf{Agent~2 (Development agent).} A separate AI agent session takes
a specific extracted feature or bug request file as input. It implements
the described change (tool description update, new tool, architecture
modification) and creates a pull request. The agent reads PR review
comments via the GitHub CLI, addresses them, and pushes updates until the
PR is approved and merged by a human reviewer.

\textbf{Quality loop.} After deployment, a platform health check confirms
the target AIRun version is live. The development agent runs smoke tests
against production and confirms that the failures documented in the
session log no longer occur.

This loop accelerated tool evolution: 15 pull requests merged in 4
weeks, with approximately 32 hours of human effort estimated across
session log authoring, PR review, and merge operations (Jan--Feb 2026).

% --------------------------------------------------
\section{Results}
\label{sec:results}

We deployed the methodology to a production deployment of AIRun serving
AI-driven incident investigation workloads for eBay's messaging platform.
The server provides access to a distributed event store (174M+ daily
events partitioned by hour) and an OpenSearch index for point lookups.

\subsection{Quantitative Results}

Table~\ref{tab:results} summarizes quantitative observations collected
during the production deployment; measurement periods vary by metric as
described below.

\textbf{Execution success rate defined.} A query is counted as an
execution success if it: (1)~passes syntactic validation against the
schema, (2)~executes without infrastructure errors (no timeouts, no auth
failures, no connection pool exhaustion), and (3)~returns a result set
within the timeout window. This metric captures infrastructure and
description-quality failures; it does not capture semantic correctness.
Queries that execute cleanly but return plausible but incomplete results
count as execution successes; such cases are addressed via description
improvements tracked in the failure lineage (Table~\ref{tab:lineage}).
Semantic correctness--whether the agent drew the right conclusion--is not
measured systematically and is identified only through human review of
individual investigations.

\begin{table}[t]
  \caption{Before/after observations from production deployment.}
  \label{tab:results}
  \centering
  \begin{tabular}{p{2.8cm}lll}
    \toprule
    Metric & Before & After & Source \\
    \midrule
    Execution success rate         & 60\%    & 85\%$^\ddagger$  & Logs \\
    Partition filter omission      & 75\%    & 5\%      & Query analysis \\
    Connection latency             & 1--2\,s & 2\,ms    & Pool metrics \\
    Auth errors                    & 10/day  & 0/day    & Logs \\
    Invest. time (documented)$^*$  & 20--30\,min$^\dagger$ & $<$3\,min & 3 cases \\
    Exploratory queries/session    & 5--6    & 1        & Session logs \\
    \bottomrule
  \end{tabular}
  \smallskip
  \begin{flushleft}
  {\footnotesize $^*$3 documented case studies; not log-measured.\\
  $^\dagger$Practitioner benchmark; not a measured baseline.\\
  $^\ddagger$Measured at end of structured data collection (Jan--Mar 2026,
  1,200+ queries). Failures of the targeted types were not observed in
  subsequent production operation; the Jan--Mar figure is the last
  systematically measured value in this original server-side
  execution-success series (see Section~\ref{sec:current-snapshot} for a
  later, separately measured snapshot).}
  \end{flushleft}
\end{table}

\textbf{Baseline clarification.} The ``before'' metrics represent the
initial deployment (MVP, Phase~1). This is a longitudinal observation of
the methodology itself: how the system improved from a minimal starting
point through iterative, failure-driven evolution.

\textbf{Partition-filter omission measurement.} We computed this metric
from 200+ AI-generated Spark SQL queries logged during Jan 2026 (before
the description change) and the same corpus window after the anti-pattern
description was deployed on Feb 13, 2026 (commit d262553). A query was
classified as an omission if its SQL text lacked a \texttt{dateAndHour}
predicate--a deterministic string check against the logged query, not
manual review. The same agent model and harness were used in both
windows.

\textbf{Execution success measurement.} Execution success was tracked
from server-side MCP logs across 1,200+ queries over Jan--Mar 2026 (47
production incident investigations). The 60\% figure reflects Weeks~1--2
of deployment (MVP, bare tool descriptions). The 85\% figure is the last
systematically measured value, at the end of the structured data
collection period.

\subsection{Current Production Snapshot (December 2026)}
\label{sec:current-snapshot}

The Jan--Mar 2026 window above remains the only period for which we
collected a structured, per-query failure catalog; we did not reconstruct
a continuous weekly trajectory from that point forward, and the following
numbers are not a continuation of that series. They are a second,
independently sourced measurement, queried on 2026-12-11 over the
preceding 30 days (2026-11-11 through 2026-12-11), from eBay's MCP
gateway access log (a different log pipeline than the Jan--Mar
measurement, which used server-side AIRun logs directly). The gateway
log records every call routed to AIRun regardless of which upstream
tool it exercises, tagged with caller identity and a coarse status
(\texttt{ok}, \texttt{timeout}, \texttt{tool\_error}, \texttt{denied},
\texttt{rate\_limited}).

Over that 30-day window, the gateway recorded 1,446 calls to AIRun:
1,354 \texttt{ok} (93.6\%), 83 \texttt{tool\_error} (5.7\%), and 9
\texttt{timeout} (0.6\%); no calls were denied or rate-limited in this
window. 21 distinct engineer accounts issued at least one call; the four
most active accounts accounted for 84.4\% of total volume, consistent
with a primarily on-call-team-driven usage pattern. A distinct account
is not necessarily a distinct daily user, and this snapshot does not
establish which team each account belongs to. We report this as a
point-in-time operational snapshot, gathered by a different measurement
method than the Jan--Mar figures, not as a replacement for or an
extension of the structured catalog: the gateway log does not carry a
root-cause category or a \texttt{failureStage} value, so a
\texttt{tool\_error} here cannot be mapped onto the
Section~\ref{sec:methodology-generic-vs-conditional} root-cause taxonomy
(Table~\ref{tab:taxonomy}) without separately pulling and reading the corresponding AIRun
ops-log entries for the correlationIds involved, which we did not do
systematically for this snapshot. We did separately spot-check AIRun's
own ops log (a service-internal log distinct from the gateway log,
added after the Jan--Mar measurement window closed) over several
multi-hour windows in the same period and found the
\texttt{failureStage=SQL\_VALIDATION} rejection path functioning as
designed against malformed and probe-like queries, and zero authentication
rejections in a clean six-hour sample--consistent with, but not a
substitute for, the gateway-level numbers above.

\subsection{Failure-to-Feature Lineage}

To make the investigation process traceable, Table~\ref{tab:lineage}
links representative production failures to their diagnosed root causes,
corresponding engineering changes, and subsequent observed outcomes.
``Observed impact'' refers to before/after observations from production
logs following each change; qualitative outcomes are labeled as such.

\begin{table}[t]
  \caption{Failure-to-feature lineage: representative documented failures,
           tool changes, and observed outcomes.}
  \label{tab:lineage}
  \centering
  \begin{tabular}{p{1.85cm}p{1.55cm}p{2.35cm}p{1.45cm}}
    \toprule
    Observation & Root Cause & Tool Change & Impact \\
    \midrule
    75\% omit partition filter &
      Ambiguous desc. &
      Anti-pattern examples + warning &
      75\%$\to$5\% \\
    \addlinespace
    5--6 exploratory queries/session &
      No cardinality context &
      Annotations added &
      5--6$\to$1 \\
    \addlinespace
    Latency 1--2\,s/query &
      New conn per request &
      HikariCP pooling &
      $\to$2\,ms \\
    \addlinespace
    Long queries timeout &
      Timeout $<$ query time &
      Three-stage async &
      5-min$+$ OK \\
    \addlinespace
    JWT 401 at 30\,min &
      Token at startup &
      Per-conn token refresh &
      10/day$\to$0 \\
    \addlinespace
    Agent picks wrong index &
      No disambiguation &
      Index discovery tool &
      Not observed to recur$^*$ \\
    \addlinespace
    No failure context &
      No debug info &
      Correlation ID + stage enum &
      Debug time: hours $\to$ under 1\,minute \\
    \bottomrule
  \end{tabular}
  \smallskip
  \begin{flushleft}
  {\footnotesize $^*$Qualitative observation, not a measured recurrence rate.}
  \end{flushleft}
\end{table}

\subsection{Development Timeline and Investment}

The MVP was implemented by two junior engineers in one week. Over the
following four weeks, 15 pull requests were merged (1,196 lines of
documentation, 340 lines of tests, 152 lines of implementation). The
code and documentation changes for these pull requests were generated
by the development agent from structured session logs, with human
review and merge. Human effort was limited to session log authoring
($\sim$15\,min/session), PR review, and merge.

Traditional incident investigation in our environment requires navigating
multiple systems sequentially--typically 20--30 minutes for an
experienced on-call engineer. Documented case studies completed targeted
investigations in under 3 minutes; the 20--30 minute estimate is provided
as operational context rather than a controlled baseline. Four engineers
joined the on-call rotation during the deployment window and conducted
independent investigations without prior system training (qualitative
observation; pre-AIRun ramp-up required weeks).

\subsection{Case Study 1: Dispatch Traffic Attribution at Scale}

\textbf{Background.} Executive stakeholders requested attribution of 778M
dispatch events over 7 days to caller pool, template, and owning
business unit across 728 templates. The analysis was not considered
feasible manually: the correlation relies on loose matching and
engineering judgement across multiple systems, with no programmatic join
path between them.

\textbf{AI-assisted approach (actual 8 hours).} The AI agent automated:
Spark SQL queries to extract template/contract pairs, batch
application log lookups (100 trace IDs at a time), caller pool
extraction from trace JSON, Routing$\leftrightarrow$Orchestration joins
across the 7-day window, template metadata enrichment, and CSV updates.
Human involvement was limited to defining requirements (1\,hr),
reviewing results (1\,hr), and resolving conflicting attribution
decisions (6\,hrs).

\textbf{Results.} 715/728 templates attributed (98.2\%) in 8 hours. The
meaningful observation is scale enabled: this analysis had not
previously been completed at full template scope; the existing workflow
required per-template manual effort.

\subsection{Case Study 2: Routing Service Retry Amplification RCA}

\textbf{Incident.} A multi-hour site degradation affecting buyer-facing
and seller-facing platform services.

\textbf{Root cause (AI-identified).} A two-bug compound failure:
(1)~a template rendering error caused permanent render failures;
(2)~a downstream delivery-layer issue caused each failed render to be
reprocessed repeatedly, producing tens of millions of buffer events
within 6 hours.

\textbf{AI-assisted investigation.} AIRun executed a Spark SQL query
spanning 5 dateAndHour partitions (requiring 223 seconds of execution
time, necessitating the async query architecture). Results identified
the highest-volume dispatch with a buffer event ratio far exceeding the
expected 1:1 ratio. Three sequential fixes were correlated against
event rate in real time.

\textbf{Output.} Complete RCA document with incident timeline, code
analysis, fix progression, and permanent fix recommendations. The
223-second query would have silently timed out under the original
synchronous architecture, illustrating the direct dependency between
the async capability and the ability to complete this RCA.

\subsection{Case Study 3: Silent Timeout Misread as Data Absence}

\textbf{Scenario.} An engineer investigated a notification drop alert.
The agent queried the event store synchronously for a 4-hour window.

\textbf{Agent behavior (before async).} The synchronous query timed out.
The agent received an empty response with no timeout signal and concluded:
\textit{``No drop events found for this campaign in the specified window.''}
This was wrong.

\textbf{Root cause.} The synchronous timeout was shorter than the Spark
execution time for a 4-hour partition scan. The agent had no mechanism
to distinguish timeout from genuine data absence.

\textbf{Fix and result.} Development agent implemented the Phase~4 async
architecture in the same session. Async query returned thousands of drop
events--data the synchronous path reported as nonexistent. Root cause
identified in under 5 minutes.

\subsection{Case Study 4: Observability Gap Blocks Debugging}

\textbf{Scenario.} A query failed and the agent logged: \textit{``MCP
query timed out silently--how do I investigate? What's the traceId?''}

\textbf{Root cause.} AIRun returned no correlation identifier on failure.
The tool developer had no log to search.

\textbf{Fix and result.} Development agent implemented the correlation ID
schema. Every invocation now writes \texttt{correlationId} to the ops
log, with the SQL/Kyuubi path additionally embedding a
\texttt{failureStage} token on failure; the agent-facing response itself
carries \texttt{correlationId} so the engineer can hand it to the tool
developer. Debug time reduced from hours to under 60 seconds via single
log search by \texttt{correlationId} (3 documented cases).

\subsection{Case Study 5: Stale Context Suppresses a Valid Investigation Path}
\label{sec:case-study-5}

\textbf{Scenario.} In June 2026, a batch session required 322
OpenSearch lookups. The project memory file stated \textit{``OpenSearch
is MCP-only.''} The agent accepted this as authoritative.

\textbf{Root cause.} The memory entry was a negative capability claim
written before a REST endpoint was deployed. Negative capability claims
decay faster than positive ones because any deployment silently
invalidates them.

\textbf{Fix and result.} The agent probed the endpoint instead of
accepting the stale record: four HTTP calls, $\sim$10 seconds. One
returned 400 (not 404)--signaling the path exists. A correctly-formed
POST confirmed functionality. This investigation is the same 322-template
attribution run quantified in Section~\ref{sec:phase5}: the REST path this
discovery unlocked is what produced the 32,100 measured tokens reported
there, an estimated saving of 584,400 tokens relative to the calculated
616,500-token MCP comparator for this workload, had the stale
``MCP-only'' record not been challenged.

\subsection{Deployment and Adoption}

AIRun is deployed as a Java/Spring Boot service on eBay's internal
Kubernetes-based platform, serving 174M+ daily events across email,
push notification, and message center channels.

The core on-call team (8 engineers) uses AIRun daily for incident
response, incident timeline reconstruction, and production support.
Three sister teams ($\sim$20 engineers) began using AIRun following a
team-internal presentation. One contributed a data source connector
extending retention from 30 days to 3+ years. Adoption beyond the
original team is a qualitative observation; usage metrics were not
collected from other teams.

% --------------------------------------------------
\section{Discussion}

\subsection{Relationship to Prior Work}

The engineering practices in this deployment relate to several lines of
prior work; we distinguish the production problem and feedback target
addressed here from these adjacent approaches.

\textbf{Tool-developer-side vs. agent-side feedback.}
Prior work on agent self-correction~\cite{shinn2023reflexion,agentdebug2025}
targets agent behavior; prompt A/B approaches~\cite{llm-patent2025} target
agent prompts. Our methodology targets the tool interface itself as the
evolution surface, with the tool developer acting on feedback.

\textbf{Failure stage classification.}
Distributed tracing~\cite{sigelman2010dapper} provides correlation IDs
for performance debugging but carries no semantics about AI agent behavior.
The \texttt{failureStage} enum enables a tool developer to determine
whether an agent failure was caused by a bad query, infrastructure, or
timeout via a single log lookup.

\textbf{Tool descriptions as error prevention.}
A tool description is not merely documentation; for an AI agent, it is
part of the operational interface. Anti-pattern annotations explain
\textit{why} a constraint exists and what happens when it is violated.
Hasan et al.~\cite{hasan2026smelly} find that 97.1\% of MCP tool
descriptions contain quality issues; our approach derives improvements
from observed production failures rather than a general quality rubric.
These are complementary: static analysis surfaces potential issues at
design time; our loop surfaces actual failures in production.

\textbf{Async architecture.}
The three-stage async progression was designed for the synchronous timeout
constraint in our production agent environment. General async job queue
literature does not address this constraint or the agent-readable error
messaging requirements of Stage~1.

\textbf{API usability and failure-driven evolution.}
Murphy-Hill et al.~\cite{murphyhill2018stopmotion} discover API usability
problems by analyzing successive developer file changes. Our work applies
a similar principle to AI agents, where several recurring failures in
our deployment were systematic and silent rather than immediately visible
to the operator.

\subsection{Portability and Scope}
\label{sec:generalizability}

The reusable engineering loop (instrument, observe, diagnose, remediate,
verify) is not architecturally tied to a particular data source or query
language; the five AIRun-specific phases are one worked application of
it, not a requirement for reuse. Within our deployment, we applied the
same loop across three integrations (two within the Jan--Mar 2026
measurement window, one contributed by a sister team beyond that window):

\textbf{Spark SQL (Kyuubi).} The initial integration. Failure catalog:
partition filter omission, connection pool latency, JWT auth expiry at
session boundary, synchronous timeout for multi-partition scans. The
anti-pattern annotation format and async architecture originated here.

\textbf{OpenSearch.} A distinct auth failure class emerged (401 errors
from token handling that did not match the Spark SQL path's refresh
behavior) but was resolved within two iterations using the failure
catalog structure from the Spark SQL integration as a template. The
existing anti-pattern format applied without modification.

\textbf{Historical data warehouse.} Contributed by a sister team after
adopting AIRun, extending event retention from 30 days to 3+ years for
long-horizon trend analysis. The team followed the same session-log and
bug-file structure; no methodology changes were required on the core team's
part. This integration is outside the Jan--Mar 2026 structured measurement
window and is reported as a qualitative portability observation.

These three integrations span a distributed SQL engine, a search index,
and a historical warehouse. The Spark SQL integration originated the
taxonomy and anti-pattern format; the OpenSearch integration introduced
one distinct failure class (the auth-handling difference above) and
reused that same format without modification; the historical warehouse
integration introduced no new failure class in what the contributing
team reported, reusing the session-log and bug-file structure unchanged.
A fourth data source integration is underway beyond the scope of this
paper, further extending the multi-source coverage. Whether these
practices transfer with similar effectiveness across organizations, agent
frameworks, and model providers remains to be evaluated. All sessions in
the measurement period used a single model and agent harness.

\textbf{Applicability when a REST API already exists.} A natural question
is whether this methodology applies only when no pre-existing REST API
exists. In our deployment this was the case: the underlying data sources
(a distributed SQL engine, a search index) have no application-layer REST
API; the MCP server owns connection pooling, async execution, auth
lifecycle, and schema mediation. However, we believe the failure-driven
evolution methodology applies even when an MCP server wraps an existing
REST API. In our experience, these description-quality and observability
gaps arise from the agent-tool interface rather than the underlying
transport. An additional motivation for a
purpose-built MCP layer over individual REST APIs is multi-source
coordination: a single agent investigation in our deployment spans SQL,
search, and trace systems. Separate REST APIs per source would require the
agent to manage context and joins across independent interfaces; a unified
MCP layer with cross-source schema annotations reduces that cognitive load
on the agent and concentrates the failure surface in one place.

\subsection{Limits of Description-Driven Error Prevention}

The methodology is calibrated for \textit{systematic} failures that recur
across sessions. Clear limits: (1)~\textbf{One-time failures} do not
justify the session-log documentation investment. (2)~\textbf{Reasoning
failures} that persist despite accurate tool descriptions may require
changes at the model or agent-workflow level rather than further
description refinement. (3)~\textbf{Handshake
token cost} dominates for very short sessions (1--2 queries). (4)~\textbf{Description
drift} occurs as schema evolves; stale descriptions actively mislead the
agent and the bootstrap loop must include a description review step on
underlying tool changes.

\subsection{Domain Knowledge vs.\ Tool Interface Knowledge}
\label{sec:domain-knowledge}

Our deployment benefited from separating two distinct knowledge layers
for AI-assisted investigation. \textbf{Tool interface knowledge} is what AIRun's handshake
delivers: how to call each tool, what parameters are required, what
constraints apply, what errors mean. \textbf{Domain workflow knowledge}
is orthogonal: given that tools work correctly, how should an
investigation proceed? In our deployment, this lives in a versioned
repository of structured markdown skill files that evolve by the same
failure-driven loop as tool descriptions.

This two-layer architecture may generalize to other multi-service
observability domains. Unlike fine-tuning, the artifacts are plain text,
version-controlled, and carry no model dependency.

\subsection{Token Efficiency as a Sustainability Consideration}

We did not measure the carbon footprint of AIRun's operation directly.
However, token efficiency was an active design constraint throughout
development: token usage was under organizational scrutiny, which made
over-querying and large result sets a visible cost. Several architectural
decisions were shaped by this pressure. The handshake tool (Phase~5)
delivers all operational context once per session rather than embedding
it in every tool description, reducing per-call description-length
overhead by an estimated 1,200 tokens for the \texttt{QueryTool} alone
(not independently verified against billed or cached token counts).
Tool descriptions instruct the agent to prefer summary aggregations
over row-level retrieval and to use locally-executed scripts for
mechanical multi-step extractions rather than repeated MCP calls. The
REST path for the 322-template attribution pipeline (Section~\ref{sec:phase5},
Case Study~5) used 32,100 measured tokens, an estimated saving of
584,400 tokens relative to the calculated MCP comparator for this
workload (616,500); this is the same measurement referenced in Case
Study~5 (Section~\ref{sec:case-study-5}), not a second, independent
instance of the pattern at this scale. We report this as a directional
design outcome rather than a measured aggregate or environmental result. Practitioners building AI tooling at scale should
treat per-query token cost as a first-class metric alongside latency and
error rate.

\subsection{Limitations}

\textbf{Measurement snapshot.} The initial 60\% execution success rate
improved to 85\% at the end of the structured data collection period
(Jan--Mar 2026). Two
categories account for the remaining failures observed during this period:
Spark SQL resource exhaustion and Kyuubi connection lifecycle failures
during pod restarts. Both are distinguishable from agent-caused failures
via \texttt{failureStage}.

\textbf{Session log quality dependency.} The development cycle is only
as effective as the session logs it consumes. Vague logs produce vague
tool changes. A structured log format is necessary for reliable
AI-implemented fixes.

\textbf{Evaluation scope.} Case studies represent investigations where
agent output was verified by a human and found correct--not a random
sample. We lack a false-conclusion rate because AIRun was adopted
organically; sessions where the agent was corrected were not
systematically logged at the outset. The 20--30 minute pre-deployment
estimate is an experienced-practitioner benchmark, not a measured result.

\textbf{Execution success vs. investigation quality.} Execution success
is measured from server-side logs, not investigation outcome quality.
A query that succeeds but returns semantically wrong results counts as
a success. We do not have a systematic estimate of the false-conclusion
rate.

\textbf{Description-driven prevention vs. server-side enforcement.}
Tool descriptions are probabilistic. Server-side safeguards (partition
filter enforcement, query rewriting) would provide stronger guarantees.
The current architecture uses descriptions as the primary prevention
layer because they generalize across failure modes without code changes;
adding server-side enforcement for high-cost failure modes is the natural
next step.

\subsection{Practitioner Adaptation Guide}
\label{sec:adaptation}

Table~\ref{tab:adaptation} summarizes the failure triggers we observed
and the remedy each one led to, validated only against our own
deployment (Section~\ref{sec:generalizability}). Most rows reflect a
remedy actually implemented and observed working; a few are not yet
measured and are marked below as candidates rather than confirmed
fixes. Whether any row transfers to a different backend, agent
harness, or model provider is untested.

\begin{table}[t]
  \caption{Observed failure triggers and remedies from our deployment.
           Entries marked candidate are untested outside this deployment
           or not independently measured.}
  \label{tab:adaptation}
  \centering
  \begin{tabular}{p{2.1cm}p{2.3cm}p{1.9cm}}
    \toprule
    Trigger & Remedy & Verify by \\
    \midrule
    Repeated omission of a required constraint &
      Correct/incorrect examples in the description &
      Omission rate among eligible calls \\
    \addlinespace
    Timeout read as absent data &
      Distinct timeout signal; async path if justified &
      Timeout vs.\ empty-result rate \\
    \addlinespace
    Auth expiry mid-session &
      Per-connection token refresh &
      Auth failure rate \\
    \addlinespace
    Repeated exploratory queries &
      Schema/cardinality annotations &
      Exploratory calls per session \\
    \addlinespace
    Stale capability assumption &
      Versioned session context; capability re-probe &
      Stale-claim recurrence \\
    \addlinespace
    Rising per-call token overhead &
      Session-level handshake, stub tool descriptions (candidate: not
      independently re-measured post-deployment) &
      Tokens per session \\
    \bottomrule
  \end{tabular}
\end{table}

Two remedies warrant an explicit caution before reuse. First, the async
path (Phase~4) closes the specific silent-failure modes we cataloged
(timeout misread as absence, Case Study~3; cross-pod result loss,
motivating Stage~3): a subsequent rework executes each query on an
external query engine with session state persisted in a durable
external store, so a pod that dies mid-query no longer loses the query
itself--any surviving pod can resume polling the same handle. Truncated
or partial result sets are explicitly rejected rather than returned as
complete, and this path is covered by a regression test. One silent-
failure mode remains open: a result or in-flight handle that expires
before a client polls it returns a not-found response that hints at
expiry in its message text, but is not reliably distinguishable from a
client polling with an invalid identifier. We treat this as an open
risk, not a resolved case, until it is either closed by a distinguishable
expiry signal or ruled out by further testing. Second, we do not
recommend silently injecting a missing time-bound predicate on a team's
behalf: a query with no time filter may need clarification from the
caller rather than a default the server supplies, since a silently
injected default can change the semantics of the query the agent
intended to run.

% --------------------------------------------------
\section{Related Work}

\textbf{Agent self-correction.} Reflexion~\cite{shinn2023reflexion} and
AgentDebug~\cite{agentdebug2025} teach agents to recover from failures.
Our methodology is the inverse: the tool developer improves the tool
based on observed agent behavior.

\textbf{LLM tool use.} ToolLLM~\cite{qin2023toolllm} characterizes agent
tool use behavior but does not address how tool developers should evolve
tools in response to observed failures.

\textbf{MCP production patterns.}
Srinivasan~\cite{mcp-patterns2026} addresses structured error semantics
for agent self-correction in MCP deployments, not developer-side failure
cataloging or the bootstrap methodology.

\textbf{Tool description optimization.} Hasan et al.~\cite{hasan2026smelly}
find that 97.1\% of MCP tool descriptions contain quality issues and
propose static augmentation heuristics. Pan~\cite{pan2026agentfirst}
proposes a specification-driven Agent-First Tool API paradigm. Our
methodology is empirically driven: changes are motivated by documented
production failures.

\textbf{API observability.} Dapper~\cite{sigelman2010dapper} provides
correlation IDs for performance debugging. Our logging schema extends
this with \texttt{failureStage} classification, giving the tool
developer a single log lookup to distinguish an agent-caused failure
from an infrastructure failure.

\textbf{LLM observability.} AgentOps~\cite{dong2024agentops} and
Moshkovich et al.~\cite{moshkovich2025beyond} address observability for
LLM agents. Our work uses observed failures to drive tool interface
evolution on the developer side.

\textbf{Tool invocation reliability.} Huang et al.~\cite{huang2026agents}
propose a 12-category error taxonomy for multi-agent systems. Our
root-cause categories focus on developer-actionable causes: ambiguous
descriptions, missing examples, infrastructure constraints.

\textbf{AIOps.} Saha and Hoi~\cite{saha2022aiops} mine root cause
knowledge from incident reports. AIRun provides real-time data access
during live investigations. SuperBench~\cite{xiong2024superbench}
validates cloud AI infrastructure proactively; AIRun is reactive and
complementary.

\textbf{Natural language database interfaces.}
Hong et al.~\cite{hong2024nli} survey LLM-based text-to-SQL systems.
These assume a clean, well-documented schema. AIRun's tool description
evolution addresses schemas with 50+ fields, undocumented constraints,
and complex partition requirements that caused systematic failures.

\textbf{API usability.}
Murphy-Hill et al.~\cite{murphyhill2018stopmotion} describe StopMotion,
which discovers API usability problems by analyzing successive developer
file changes. Peldszus et al.~\cite{peldszus2026restusability} identify
eight factors influencing REST API usability. Our failure taxonomy and
anti-pattern format operationalize these insights for AI agent consumers.

% --------------------------------------------------
\section{Lessons from Production Operation}

Six months of production operation produced the following lessons in our
deployment:

\textbf{Production failures surface constraints missed during initial
design.} The production capabilities added after the initial MVP
were motivated by documented production failures. The partition filter
warning exists because 75\% of AI-generated queries in the initial
measurement window omitted the required partition filter. The async
architecture exists because a live RCA produced a 223-second query. These
requirements were not identified during initial design and became apparent
through production usage. For observability tooling whose usage patterns
are unknowable before deployment, iterative bootstrapping may expose
requirements that initial specification misses.

\textbf{A tool description is not merely documentation; for an AI agent,
it is part of the operational interface.} Reducing partition filter
omission from 75\% to 5\% required no code change--only a rewrite of a
tool description. It warrants the same engineering rigor as the API
contract itself.

\textbf{Silent failures can produce incorrect agent conclusions.}
Two of the five case studies illustrate the pattern. Case Study~3's
synchronous timeout produced no signal distinguishing it from genuine
data absence, so the agent read an empty response as an empty result:
a timeout with no signal, misread as absent data. Case Study~4's query
failure carried no correlation identifier, leaving the tool developer
with no log to search. In Case Study~3, the silent timeout led the
agent to conclude no drop events existed--when thousands did. In each
case, the investigation stalled not because the answer was unavailable
but because the failure mode was invisible. Observability of the tool
itself is a first-class requirement for AI-consumable tooling.

\textbf{AI agents interact with experience levels in both directions.}
Junior engineers tended to accept agent conclusions at face value; senior
engineers occasionally overrode correct conclusions based on tribal
knowledge. The mitigation was a prompt constraint requiring the agent to
ground every conclusion in production data and state unexplained-but-plausible
scenarios as hypotheses. This made the evidence chain explicit for both
audiences.

\textbf{Session logs are write-ahead logs for human-AI collaboration.}
A structured session log enables resumption when an agentic session ends
without repeating prior work. Patterns that recur become \texttt{.md}
skill files in a versioned repository, enabling consistent repetition of
complex workflows despite LLM non-determinism.

\textbf{The development loop improves with its tooling.}
When a higher-quality internal review tool became available mid-project,
the same integration allowed the development agent to fetch and address
the new comments autonomously--no loop changes required.

% --------------------------------------------------
\section{Future Work}

\textbf{Proactive detection.} AIRun is reactive: engineers use it after
an alert fires. The natural next phase is an AI agent that continuously
monitors platform metrics and generates a draft RCA document before an
engineer is paged. The required MCP tools are already deployed; the
remaining work is a scheduled agent session with a structured output
format that can be posted to an incident channel automatically.

\textbf{Automated remediation.} Case Study~2 showed the potential: the
agent identified the exact configuration change and the commit that
introduced the retry amplification. Future work closes this loop by
letting the development agent draft a remediation pull request for human
approval, using the same Agent~2 session structure described in
Section~\ref{sec:loop}.

\textbf{Server-side constraint enforcement.} Description-driven prevention
is probabilistic. High-cost failure modes--particularly partition filter
omission on a 174M+ daily event table--warrant server-side enforcement as
a backstop. Candidate mechanisms include rejecting a query that omits
\texttt{dateAndHour} with an explicit recommendation to add it (rather
than silently supplying a default, consistent with Section~\ref{sec:adaptation}'s
caution against changing query semantics on the caller's behalf) and
query cost estimation before submission. These would replace
description-only prevention for the most expensive failure class while
leaving the broader methodology unchanged.

\textbf{Failure taxonomy at scale.} The current taxonomy was derived from
89 failures across the two data source integrations (Spark SQL,
OpenSearch) within the Jan--Mar 2026 structured measurement window at one
site; the historical-warehouse integration (Section~\ref{sec:generalizability})
was contributed afterward and is not part of this count. A
multi-organization study using this taxonomy as a shared classification
scheme would enable quantified prevalence rates per category, helping tool
developers prioritize which failure modes to address first.

\textbf{Cross-team session log aggregation.} Three sister teams adopted
AIRun following a team-internal presentation. Their investigation sessions
likely surface new failure patterns against the same tools. A lightweight
opt-in mechanism for contributing session logs to a shared failure catalog
would accelerate the methodology for subsequent adopters without requiring
dedicated observability investment.

% --------------------------------------------------
\section{Conclusion}

We have described six months of production experience developing and
operating AIRun, a failure-driven MCP observability server at eBay.
The central observation is that tool descriptions are part of the
operational interface for AI agents, and they benefit from evolution
based on observed failure patterns rather than being written to spec and
left static.

Across 1,200+ production agent queries and 89 documented failures,
execution success increased from 60\% in the initial deployment to
85\% at the end of the structured data collection period, while
partition-filter omission decreased from 75\% to 5\%. A separate
December 2026 gateway-log snapshot recorded 1,446 calls from 21 engineer
accounts with a 93.6\% call success rate, providing evidence of continued
production use beyond the original investigation period. The Closed-Loop
Concurrent Agent
Development Cycle delivered 15 pull requests in four weeks at
approximately 32 human hours.

The failure taxonomy, anti-pattern description format, correlation ID
schema, and async architecture are engineering practices that
practitioners building production AI tooling can evaluate and adapt.
Whether they transfer with similar effectiveness across organizations,
agent frameworks, and model providers is an open empirical question.

% --------------------------------------------------
\paragraph{AI Usage Disclosure.} Claude (Anthropic) was utilized to
generate sections of this work, including text, tables, code, and
citations.

\section*{Acknowledgment}

The authors thank eBay's Global Technology organization for providing
the team space to experiment with this work before its value was apparent,
and the observability platform team for building the production monitoring
and telemetry tooling that AIRun's agents rely on during investigations.
Thanks to the on-call engineers whose production investigations generated
the failure corpus that drove this methodology.

% --------------------------------------------------
\bibliographystyle{IEEEtran}

\end{document}